\documentclass[aip,cha,reprint,amsmath,amssymb,nofootinbib,floatfix]{revtex4-2}
\usepackage{graphicx,bm,booktabs,amsthm}
\usepackage[most]{tcolorbox}
\newtcolorbox{ideabox}[2][]{breakable,enhanced,colback=blue!4,colframe=blue!45!black,boxrule=0.5pt,arc=1.5pt,
  left=5pt,right=5pt,top=4pt,bottom=4pt,fontupper=\small,title={#2},fonttitle=\small\bfseries,
  coltitle=blue!45!black,colbacktitle=blue!4,titlerule=0pt,toptitle=1pt,bottomtitle=0pt,#1}
\newtcolorbox{conjbox}[1][]{enhanced,unbreakable,colback=yellow!30,colframe=red,boxrule=0.6pt,
  sharpish corners,left=5pt,right=5pt,top=3pt,bottom=3pt,fontupper=\small,title={Conjecture},
  fonttitle=\small\bfseries,center title,#1}
\newtheorem{theorem}{Theorem}

\newtheorem{proposition}{Proposition}

\newcommand{\R}{\mathbb{R}}
\newcommand{\dd}{\mathrm{d}}
\newcommand{\BelowArXiv}{arXiv (2026), submitted}

\begin{document}

\title{Below 3/4: Kuramoto networks with connectivity 0.717 are globally synchronizing}

\author{Kevin P. O'Keeffe}
\email{kevin.p.okeeffe@gmail.com}
\affiliation{Starling Research Institute, Seattle, WA 98112, USA}

\date{\today}


\begin{abstract}
Kassabov, Strogatz and Townsend proved that identical Kuramoto oscillators synchronize from almost
every initial condition when each is coupled to at least $3/4$ of the others. A companion paper showed
that at connectivity $0.717$ sync is already the only local minimum of the energy. That alone does not certify
global synchronization: a saddle that is flat to second order can still attract a positive volume of initial conditions, as the
origin does for $\dot x=-x^2$. The flat saddles that survive at $0.717$ have their oscillators in four
groups a quarter turn apart. Near each one the slow motion runs, to leading order, downhill on the
product $x_1x_2x_3$ of the three angles by which the groups rotate against each other, and we show that
it captures only a set of zero volume. So almost every initial condition synchronizes at connectivity
$0.717$, and the static and dynamical thresholds both lie in $[0.6929,0.717]$.
\end{abstract}

\maketitle

\begin{quotation}
\noindent\textbf{When a network of identical oscillators is wired densely enough, almost every starting
condition ends in sync. How dense is dense enough? For the Kuramoto model, Kassabov, Strogatz and
Townsend showed that it suffices for every oscillator to be coupled to $3/4$ of the others, and a
companion paper showed that at $0.717$ sync is already the only valley in the energy landscape. But a
ball rolling downhill can also come to rest on a mountain pass, if the pass is flat enough on top, and
such flat passes survive at $0.717$. On them the oscillators sit in four groups a quarter turn apart.
We show that the ways the groups can twist against each other always tilt the pass enough to tip the
ball off, except from a vanishing fraction of starting points. Almost every starting condition
synchronizes.}
\end{quotation}

\section{Introduction}\label{sec:intro}

\begin{figure}[t]
\centering
\includegraphics[width=\columnwidth]{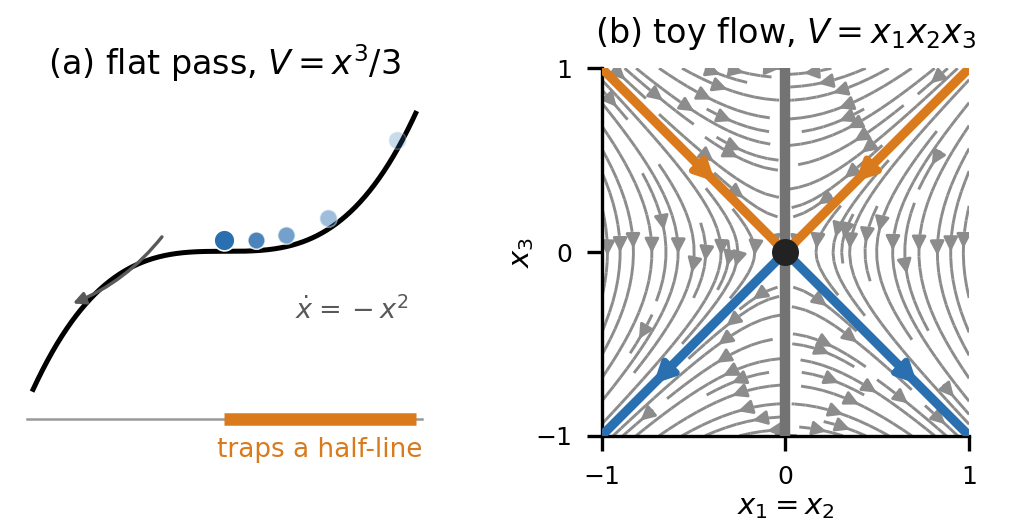}
\caption{Key mechanism of this paper: a flat pass can trap a positive volume of initial conditions (a),
but a pass whose energy is a product traps only zero volume (b). A ball rolling downhill
($\dot x=-\nabla V$) can come to rest on a flat pass; orange marks the initial conditions that end there.
(a) $V=x^3/3$: balls starting at $x>0$ stop on the flat top, following $\dot x=-x^2$ [Eq.~\eqref{eq:x2}],
so the pass traps a half-line of positive length. (b) The toy flow of Eq.~\eqref{eq:toy},
$V=x_1x_2x_3$, which has the leading energy of this paper's pass; the $x_k$ are angles by which four
groups of oscillators rotate against each other (Sec.~\ref{sec:three}). On the slice $x_1=x_2$ only two
rays flow in; the rest slide off, except on the vertical axis, a line of equilibria. In three
dimensions the toy traps four half-lines: zero volume.}
\label{fig:pass}
\end{figure}

\begin{figure*}[t]
\centering
\includegraphics[width=\textwidth]{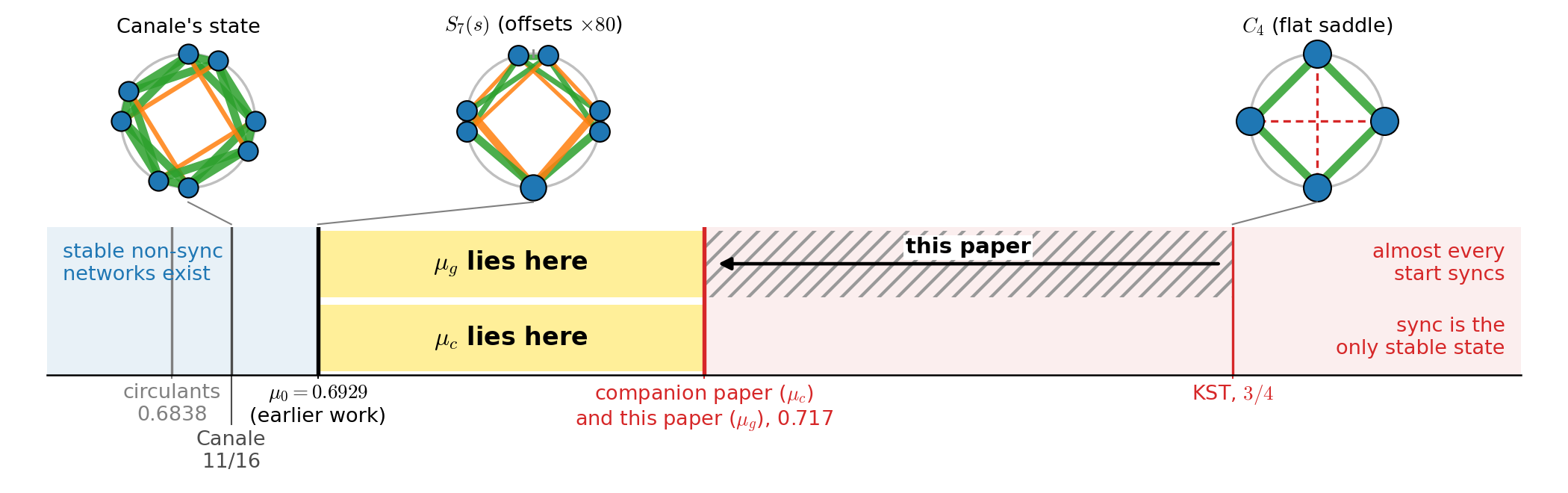}
\caption{Where $\mu_c$ and $\mu_g$ stand. Below the window (blue), networks with stable unsynchronized
states are known: the best circulants~\cite{Yoneda2021}, Canale's eight-cluster state~\cite{Canale2022}, and the split states of
Ref.~\onlinecite{OKeeffeLB}, whose connectivity approaches $\mu_0\approx0.6929$. Above it (red), sync is proved to be the only stable state down to
$0.717$~\cite{OKeeffeUB}, improving the $3/4$ of Kassabov, Strogatz and Townsend~\cite{KST2021}. The flat saddle $C_4$ has
augmented degree exactly $3/4$, and its connectivity approaches $3/4$ as the groups grow. This paper moves the dynamical bound from $3/4$ to $0.717$ (arrow), so both
thresholds now lie in $[0.6929,0.717]$. Thumbnails show states on the phase circle: dots are clusters,
with area proportional to mass; chords are links between clusters, green when complete and orange when
partial. In $C_4$ the absent links between opposite clusters are dashed red.}
\label{fig:window}
\end{figure*}

Consider $n$ identical oscillators with phases $\theta_j$ on a simple undirected graph with adjacency
matrix $A$,
\begin{equation}
\dot\theta_j=\sum_{k=1}^{n}A_{jk}\sin(\theta_k-\theta_j),\qquad j=1,\dots,n,
\label{eq:kuramoto}
\end{equation}
written in the frame rotating with their common frequency, with the coupling strength set to $1$ by
rescaling time. Each link pulls its two oscillators
together, and the whole system rolls downhill, $\dot\theta_j=-\partial V/\partial\theta_j$, on the
energy landscape
\begin{equation}
V(\theta)=\sum_{j<k}A_{jk}\bigl[1-\cos(\theta_j-\theta_k)\bigr].
\label{eq:potential}
\end{equation}
At the bottom of the landscape, $V=0$, linked oscillators are in phase; on a connected graph this is
sync. On sparse graphs trajectories need not get there: a ring of five or more oscillators has stable twisted states~\cite{WSG2006}. On dense
graphs they do. Following Refs.~\onlinecite{Taylor2012,KST2021}, we measure density by the
\emph{connectivity} $\mu=\delta/(n-1)$ for $n\ge2$, where $\delta$ is the minimum degree, the smallest
number of neighbors of any oscillator.

``Dense graphs synchronize'' can be made precise in two ways, and this paper is about the gap between
them. The \emph{static} version asks that sync be the only local minimum of $V$; its critical
connectivity $\mu_c$ is the infimum of the $\mu$ for which this holds on every graph with connectivity at
least $\mu$. The \emph{dynamical} version asks that almost every initial condition, in the sense of
volume on the torus of phases, end in sync; call its critical connectivity $\mu_g$. For an experiment,
or an optimization algorithm, that starts the oscillators at random, it is the dynamical version that
matters. It is also the harder one: an unsynchronized minimum is stable~\cite{AbsilKurdyka2006} and holds
on to a small ball of initial conditions, so $\mu_c\le\mu_g$. Kassabov, Strogatz and Townsend proved the
dynamical version at $3/4$~\cite{KST2021}, so $\mu_c\le\mu_g\le3/4$.

The static window has since narrowed. After earlier upper bounds~\cite{Taylor2012,Ling2019,LuSteinerberger2020}
and lower bounds~\cite{TSS2020}, Lepsveridze and Zhang proved $\mu_c<3/4$~\cite{LZ2026}. In a
companion paper we gave the first explicit bound, $\mu_c\le0.717$~\cite{OKeeffeUB}, and in earlier work we built
networks whose stable unsynchronized states approach connectivity
$\mu_0=0.6929\ldots$~\cite{OKeeffeLB}. All of these results concern the static version. For the dynamical
threshold, $3/4$ remained the best bound.

Why should the two differ? Because an equilibrium need not be stable to trap trajectories. The simplest
example is the origin of
\begin{equation}
\dot x=-x^2,
\label{eq:x2}
\end{equation}
the gradient flow of the energy $x^3/3$ [Fig.~\ref{fig:pass}(a)]. The origin is not a minimum, yet
every starting point with $x>0$ flows into it: a \emph{degenerate saddle}, flat to second order, can
capture a positive volume.

Such saddles exist on dense networks. On the networks Townsend, Stillman and Strogatz found at the
razor's edge of stability~\cite{TSS2020,KST2021}, the oscillators sit in four equal groups a quarter turn
apart, a state we call $C_4$ [Fig.~\ref{fig:modes}(a)]. It has $n-1$ directions of motion (the phases, modulo a common
rotation). Along $n-4$ of them it is stiff, but along the three rigid rotations of the groups against
each other it is flat to second order, and it is a saddle only at third order. Lepsveridze and Zhang singled out such exactly clustered states as the remaining dynamical
problem (Remark~1 of Ref.~\onlinecite{LZ2026}). At connectivity $0.717$ they are the whole problem: the
companion paper leaves \emph{square states}, in which every phase sits at one of the four corners of a square, as
in $C_4$ (Sec.~\ref{sec:where}), as the only flat equilibria besides sync. If $C_4$ behaved like Eq.~\eqref{eq:x2}, almost-global
synchrony would fail even though sync is the only minimum.

We show that $C_4$, and every other unsynchronized flat square state, does not: it traps a set of zero volume
[Fig.~\ref{fig:pass}(b)].

\begin{theorem}[Main result]\label{thm:main}
Let $G$ be a simple graph on $n$ vertices with minimum degree $\delta$, and suppose that its \emph{augmented degree}
$\widehat\mu=(\delta+1)/n$, which counts each oscillator as its own neighbor, satisfies $\widehat\mu\ge0.717$. Then for almost every initial condition $\theta(0)$ on the torus
$[0,2\pi)^n$, the solution of Eq.~\eqref{eq:kuramoto} synchronizes: $\theta_j(t)\to\theta_\infty$ for
every $j$. For $n\ge2$, since $\widehat\mu\ge\mu$, this holds whenever $\mu\ge0.717$, so $\mu_g\le0.717$.
\end{theorem}

Together with the lower bound of
Ref.~\onlinecite{OKeeffeLB},
\begin{equation}
0.6929\ldots=\mu_0\le\mu_c\le\mu_g\le0.717,
\label{eq:window}
\end{equation}
so the static and dynamical thresholds now share one window (Fig.~\ref{fig:window}). We know neither exactly, and we do not
know whether they are equal.

The proof strategy is simple. (i) List the candidate attractors besides sync: every place a trajectory
could end. (ii) Show that together they attract only a zero-volume set of initial conditions. (iii) Conclude that
almost every start ends at sync. Section~\ref{sec:where} shortens the list to one
candidate, the flat square states. Section~\ref{sec:three} finds their slow
motion, Sec.~\ref{sec:product} shows why that motion has a zero-volume basin, and Sec.~\ref{sec:lift}
lifts the result to the whole network. Proofs are in the Appendixes.

\section{Square states: the only candidate attractors besides sync}\label{sec:where}

We begin with step (i), the list. Three facts build it: every trajectory ends at a single
equilibrium, so the candidates are equilibria; ordinary saddles attract zero volume; and at
connectivity $0.717$ the only other candidates are square states.

\begin{figure*}[t]
\centering
\includegraphics[width=0.92\textwidth]{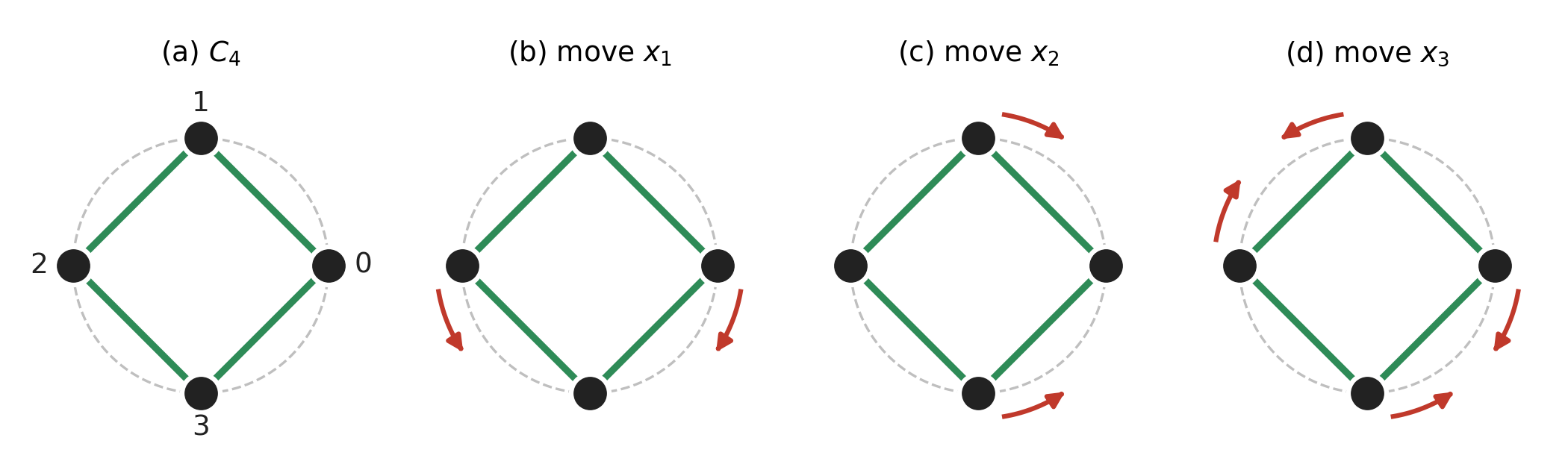}
\caption{(a) The square state $C_4$: four equal groups of oscillators a quarter turn apart (dots), adjacent
groups linked (green), opposite groups unlinked. Groups are numbered $0$--$3$ counterclockwise.
(b)--(d) Its three neutral directions, rigid rotations of whole groups. (b) $x_1$: groups $0$ and $2$
counter-rotate. (c) $x_2$: groups $1$ and $3$ counter-rotate. (d) $x_3$: the pairs $\{0,2\}$ and
$\{1,3\}$ counter-rotate. Any one move alone leaves the energy exactly unchanged; the energy changes
only when all three act at once, by $4m\sin x_1\sin x_2\sin x_3$ [Eq.~\eqref{eq:product}], where $m$ is the
number of links between each adjacent pair of groups and $x_1,x_2,x_3$ are defined in Eq.~\eqref{eq:xdef}.}
\label{fig:modes}
\end{figure*}

\paragraph*{Every trajectory stops.} The energy falls, $\dot V=-\sum_j\dot\theta_j^2$, so motion dies out.
Because $V$ is analytic, Łojasiewicz's inequality also rules out creeping forever along a family of
equilibria: each trajectory converges to a single equilibrium (Appendix~\ref{app:saddles};
Refs.~\onlinecite{Lojasiewicz1963,KMP2000}). We sort the equilibria by the eigenvalues of the Hessian
of $V$ (Table~\ref{tab:endpoints}).

\begin{table}[t]
\caption{Where trajectories can end, for $\widehat\mu\ge0.717$. ``Volume'' is the volume of the set of
initial conditions that converge to each kind of equilibrium. Flat means that the Hessian has no
negative eigenvalue but may have zero ones; the zero eigenvalue of common rotation is ignored throughout.}
\label{tab:endpoints}
\small
\begin{ruledtabular}
\begin{tabular}{p{0.36\columnwidth}p{0.16\columnwidth}p{0.36\columnwidth}}
equilibrium & volume & reason \tabularnewline
\hline
sync & the rest & what is left \tabularnewline
\raggedright ordinary saddle (a negative eigenvalue) & zero &
\raggedright expanding direction (Appendix~\ref{app:saddles}) \tabularnewline
\raggedright flat, not a square state & none &
\raggedright companion paper~\cite{OKeeffeUB} \tabularnewline
\raggedright flat square state, unsynchronized & zero &
\raggedright this paper, Secs.~\ref{sec:three}--\ref{sec:lift} \tabularnewline
\end{tabular}
\end{ruledtabular}
\end{table}

\emph{Ordinary saddles.} An equilibrium with a negative eigenvalue has a downhill escape route. The
initial conditions that stay near it lie on a lower-dimensional surface, which has zero volume
(Appendix~\ref{app:saddles}; Ref.~\onlinecite{PanageasPiliouras2017}).

\emph{Flat equilibria.} The rest have no negative eigenvalue, only zero or positive ones; we call them
\emph{flat} (after their zero eigenvalues, whose number varies; sync has none). Here the companion
paper~\cite{OKeeffeUB} does the work. Its tool is a measure of distance from the square states,
\begin{equation}
D_4=1-|\rho_4|^2,\qquad \rho_4=\frac1n\sum_{j=1}^ne^{4i\theta_j},
\label{eq:D4}
\end{equation}
which vanishes exactly when every phase sits at one of the four corners $\theta_*+k\pi/2$, $k=0,1,2,3$,
of a square (sync counts, with every phase on one corner). It shows that at $\widehat\mu\ge0.717$ no flat equilibrium has
$D_4>0$, by exact certificates far from a square (its Theorem~2) and by an explicit rotation with
negative second variation near one (its Theorem~3). So a flat equilibrium must have $D_4=0$; that is,

\begin{proposition}[From Ref.~\onlinecite{OKeeffeUB}]\label{prop:psd}
If $\widehat\mu\ge0.717$, every unsynchronized flat equilibrium of Eq.~\eqref{eq:kuramoto} is a square
state.
\end{proposition}

So one kind of endpoint is left, the last row of Table~\ref{tab:endpoints}: unsynchronized flat square
states. At these densities each one occupies all four corners and has exactly three zero eigenvalues
(Appendix~\ref{app:square}); the simplest is $C_4$ [Fig.~\ref{fig:modes}(a)]. None of them is a minimum:
the energy drops at third order when two groups rotate against each other~\cite{LZ2026} (Lemma~1 of
Ref.~\onlinecite{OKeeffeUB}). But a saddle that shows itself only at third order might still attract a
positive volume of initial conditions, as Eq.~\eqref{eq:x2} does.

\section{How attractive are square states? A three-dimensional flow decides}\label{sec:three}

So the theorem comes down to one claim: the \emph{basin} of each unsynchronized flat square state, the set of
initial conditions that end up there, has zero volume. Second order cannot settle this, because these states are flat; we need
to know how trajectories actually move near one. This section reduces the question to three
dimensions. Near a flat square state all but three directions, modulo common rotation, are stiff. The three free
ones are the rigid rotations of the groups against each other, and along them the energy is an exact
product of sines. The motion near the state then follows a three-dimensional reduced flow, with leading
term Eq.~\eqref{eq:reduced}.
Section~\ref{sec:product} shows that its basin has zero volume, and Sec.~\ref{sec:lift} carries the
result back to the whole network.

\paragraph*{What a flat square state looks like.} Figure~\ref{fig:modes}(a) shows the simplest unsynchronized one,
$C_4$: four equal groups, with every oscillator linked to all others in its own group and in the two
adjacent groups, and to none in the opposite group. General flat square states can have unequal groups
and irregular wiring. Number the four \emph{groups} of oscillators $B_0,B_1,B_2,B_3$ counterclockwise from
the corner $\theta_*$, and let $n_j$ be the number of oscillators in $B_j$. Three facts follow from the
Hessian and the equilibrium condition, which says that the pulls $\sin(\theta_j-\theta_i)$ on each
oscillator from its neighbors cancel (``torque balance''; Appendix~\ref{app:square}). First, opposite groups are
not linked. A link between them has $\cos\pi=-1$, so it is stretched to its maximum, and rotating one
group rigidly would lower the energy at second order, contradicting flatness. Second, each oscillator
has as many neighbors a quarter turn ahead as a quarter turn behind, since these pull on it with
$\sin(\pm\pi/2)=\pm1$ and the torques must cancel. Summing over a group, every pair of adjacent groups
is joined by the same number of links, which we call $m$. Third, $m>0$: otherwise no links would join
the groups, but at this density the graph is connected, so all oscillators would sit in one group, which
is sync.

\paragraph*{Its flat directions.} At a square state, links inside a group are relaxed ($\cos0=1$) and
links between adjacent groups are at right angles ($\cos(\pi/2)=0$). A link at a right angle has no
stiffness, so the Hessian sees only the links inside groups: it is the sum of four graph Laplacians, one
per group. A Laplacian has one zero eigenvalue for each connected piece of its graph, and at
$\widehat\mu>0.7$ each group is connected internally (Appendix~\ref{app:square}). So the Hessian has exactly four zero eigenvalues, the rigid rotations of the four groups. Removing
common rotation leaves \emph{three neutral directions} [Fig.~\ref{fig:modes}(b)--(d)]. Every other
eigenvalue is at least $5n(\widehat\mu-0.7)$, which is $0.085\,n$ at $\widehat\mu=0.717$. Perturbations
that deform a group therefore relax quickly, and what remains is the slow motion of rigid groups.
Along the stiff directions the energy rises; what it does along the three neutral ones decides
everything.

\paragraph*{The energy along the neutral directions.} Rotate each group $B_j$ rigidly by a small angle
$s_j$. The links from $B_j$ to the next group, $B_{j+1}$, open from $\pi/2$ by the gap $d_j=s_{j+1}-s_j$
(indices modulo $4$), and the four gaps add up to zero, $d_0+d_1+d_2+d_3=0$. Each of the $m$ links
between $B_j$ and $B_{j+1}$ now has energy $1-\cos(\pi/2+d_j)=1+\sin d_j$. Links inside groups are not
stretched, and there are no other links. So the energy is exactly
\begin{equation}
V=V_*+m\,(\sin d_0+\sin d_1+\sin d_2+\sin d_3),
\label{eq:sum}
\end{equation}
where $V_*=4m$ is the energy of the square state itself. Three independent gap combinations describe all
rigid motions up to common rotation, and one choice turns the sum into a product [Fig.~\ref{fig:modes}(b)--(d)]:
\begin{equation}
x_1=\frac{d_0+d_1}{2},\qquad x_2=\frac{d_1+d_2}{2},\qquad x_3=\frac{d_0+d_2}{2},
\label{eq:xdef}
\end{equation}
so that $d_0=x_1-x_2+x_3$, $d_1=x_1+x_2-x_3$, $d_2=-x_1+x_2+x_3$ and
$d_3=-x_1-x_2-x_3$. The sine-addition formulas turn Eq.~\eqref{eq:sum} into
\begin{equation}
V-V_*=4m\sin x_1\sin x_2\sin x_3.
\label{eq:product}
\end{equation}
This identity is exact for every flat square state, whatever the group sizes and however irregular the
wiring. It explains the flatness. Moving along one direction alone, say $x_1$, changes the gaps by
$(x_1,x_1,-x_1,-x_1)$: two sets of links open and two close by the same amount, and the energy does not
change at all. In fact each axis is a line of equilibria. The energy changes only when all three moves
act together, and then only at third order, $V-V_*\approx4m\,x_1x_2x_3$. The cubic descent of the static
problem~\cite{LZ2026,OKeeffeUB}, rotating $B_0$ by $t$ and $B_1$ by $-t$, is one such combined move,
$(x_1,x_2,x_3)=(-t/2,t/2,-t)$, with $V-V_*\approx mt^3$.

\begin{figure}[t]
\centering
\includegraphics[width=0.6\columnwidth]{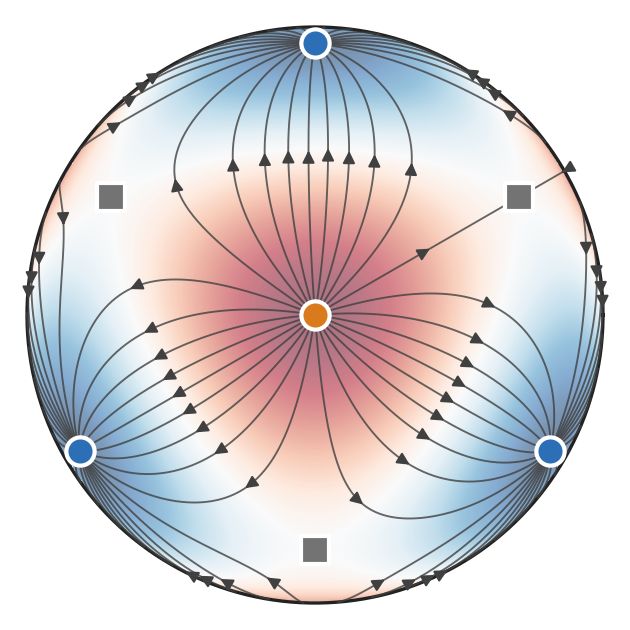}
\caption{Directions of approach to the product saddle, seen on a small sphere around it
(view along $(1,1,1)$; color: $x_1x_2x_3$, red positive, blue negative). Directions slide downhill on
$x_1x_2x_3$ (thin lines). The radius shrinks only where $x_1x_2x_3>0$, but there the directions are pushed
away from the maxima (orange dot). Where directions collect, at the minima (blue dots), the radius grows.
Grey squares: the axes, which are saddles on the sphere.}
\label{fig:cubic}
\end{figure}

\paragraph*{The slow dynamics.} The gradient flow measures distance in the oscillators' own phases, so
in the rigid coordinates $x=(x_1,x_2,x_3)$ it picks up a \emph{mass matrix}: turning a big group takes
more phase motion than turning a small one. Under the motion $x$, groups
$B_0,\dots,B_3$ shift by $(0,\;x_1-x_2+x_3,\;2x_1,\;x_1+x_2+x_3)$; subtracting the mean shift
over all $n$ oscillators gives each oscillator $i$ a displacement $\sum_kJ_{ik}x_k$, which defines the $n\times3$ matrix $J$. The
mass matrix is
\begin{equation}
M_{kl}=\sum_{i=1}^nJ_{ik}J_{il},
\label{eq:mass}
\end{equation}
a symmetric positive definite $3\times3$ matrix; for four equal groups it is $(n/4)\,\mathrm{diag}(2,2,1)$.
Near the square state the stiff directions relax, and trajectories approach the motion on a
three-dimensional \emph{center manifold}, an invariant surface tangent to the rigid moves at the square
state (Appendix~\ref{app:center}). On it,
\begin{equation}
\dot x=-4m\,M^{-1}\nabla(x_1x_2x_3)+O(|x|^3).
\label{eq:reduced}
\end{equation}
Here $\nabla$ acts on $(x_1,x_2,x_3)$. The leading term is the downhill direction of the cubic in Eq.~\eqref{eq:product},
measured with the mass matrix. On the center manifold, the slaved deformations within groups change the rigid energy only at
fourth order, so they change only the remainder. Equation~\eqref{eq:reduced} is the three-dimensional flow advertised by the section title. Next we
show that its basin, the set of initial conditions that reach the origin, has zero volume.

\section{Square-state basins have zero volume in three dimensions}\label{sec:product}

The reason is that the energy is a product. A stripped-down version of Eq.~\eqref{eq:reduced} shows this
exactly, and a picture that separates distance from direction shows why it survives in general.

\begin{figure*}[t]
\centering
\includegraphics[width=0.95\textwidth]{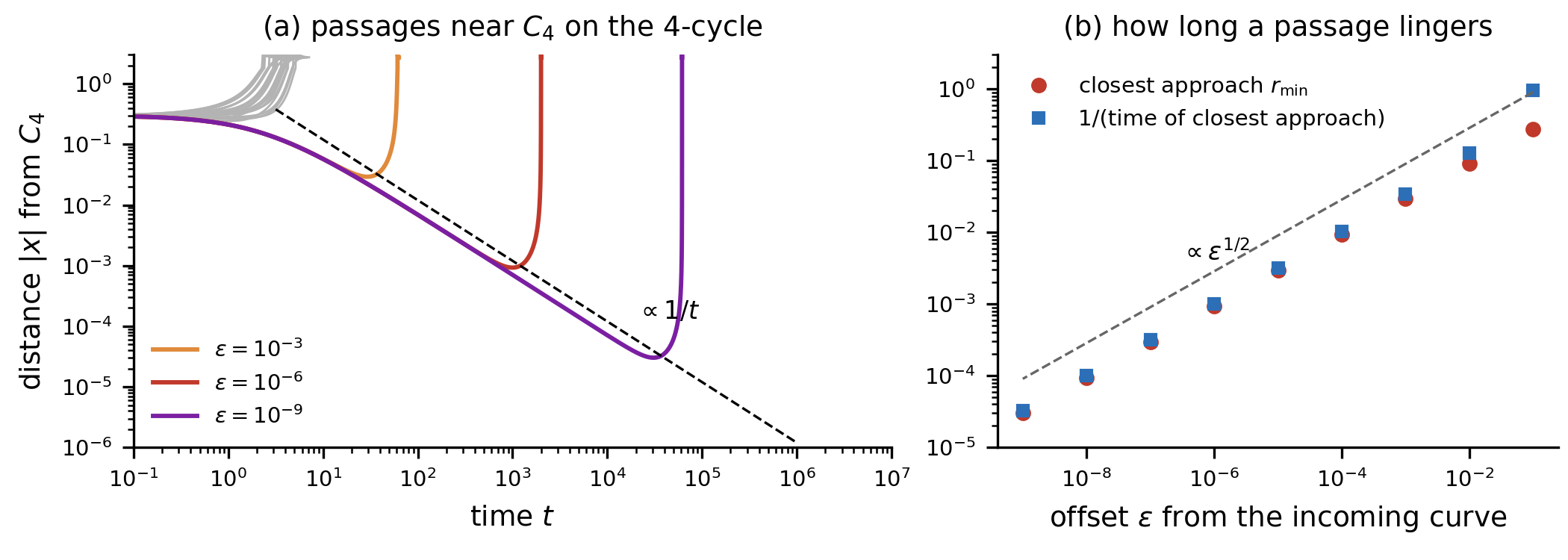}
\caption{The four-cycle graph, simulated with the full Eq.~\eqref{eq:kuramoto}. Its splay state is
$C_4$ with $m=1$, and its center coordinates $x$ [Eq.~\eqref{eq:xdef}] cover all states up to common
rotation. (a) Distance $|x|$ from $C_4$ versus time. Grey: $25$ random starts at distance $0.3$; all
pass by and synchronize. Color: initial conditions on the incoming curve, displaced sideways by $\epsilon$. They
approach along $|x|\propto1/t$ (dashed), as in Eq.~\eqref{eq:x2}, linger, and leave to sync. (b) The
closest approach (circles) and the inverse of the time at which it occurs (squares) both scale as
$\epsilon^{1/2}$ (fitted exponents $0.499$ and $0.510$), as predicted by Eqs.~\eqref{eq:radial} and
\eqref{eq:angular}.}
\label{fig:ring}
\end{figure*}

\paragraph*{A solvable toy.} Take $M$ proportional to the identity, drop the remainder and rescale time.
This leaves
\begin{equation}
\dot x_1=-x_2x_3,\qquad \dot x_2=-x_1x_3,\qquad \dot x_3=-x_1x_2,
\label{eq:toy}
\end{equation}
the gradient flow of $P=x_1x_2x_3$. Multiply each equation by its own variable:
$\tfrac{\dd}{\dd t}(x_1^2/2)=\tfrac{\dd}{\dd t}(x_2^2/2)=\tfrac{\dd}{\dd t}(x_3^2/2)=-x_1x_2x_3$. So the
differences $x_1^2-x_2^2$ and $x_2^2-x_3^2$ are conserved. A trajectory that reaches the origin has both
differences zero, so it must have had $|x_1|=|x_2|=|x_3|$ all along. These are the four diagonal lines
$x=s\,(\sigma_1,\sigma_2,\sigma_3)$ with signs $\sigma_k=\pm1$. On each, the motion is
$\dot s=-\sigma_1\sigma_2\sigma_3\,s^2$, which is Eq.~\eqref{eq:x2} again, and it reaches the origin only
from the half where $x_1x_2x_3>0$. The set of initial conditions that flows into the origin is therefore
four half-lines, and it has zero volume [Fig.~\ref{fig:pass}(b)]. The one-dimensional trap of
Eq.~\eqref{eq:x2} [Fig.~\ref{fig:pass}(a)] survives, but only along these thin lines: everywhere else,
apart from the stationary axes, the flow has room to slide sideways, and it does.

\paragraph*{Distance and direction.} The toy's conservation laws are special, so we need a reason that
does not use them. Zoom in on the saddle and separate distance from direction: write $x=r\,\omega$, with
$r=|x|$ and $\omega$ a point on the unit sphere. Because $P$ is a cubic, $\omega\cdot\nabla
P(\omega)=3P(\omega)$ and $\nabla P(r\omega)=r^2\nabla P(\omega)$. The toy flow $\dot x=-\nabla P$ then
splits into
\begin{align}
\dot r&=-3\,r^2\,P(\omega),\label{eq:radial}\\
\dot\omega&=-r\,\bigl[\nabla P(\omega)-3P(\omega)\,\omega\bigr].\label{eq:angular}
\end{align}
The bracket is the part of $\nabla P$ along the sphere. So the direction $\omega$ slides downhill on the
sphere, on the landscape $P(\omega)$, while the distance shrinks only where $P(\omega)>0$. The direction moves on the slow clock $\int r\,\dd t$, which runs forever for any trajectory that
approaches the saddle (Appendix~\ref{app:cubic}), so the sliding has time to act. A trajectory
that reaches the saddle must end up pointing along a direction where the sliding stops, a critical point
of $P$ on the sphere. There are $14$ of them (Fig.~\ref{fig:cubic}):
\begin{itemize}
\item Four \emph{maxima}, $\omega=(\sigma_1,\sigma_2,\sigma_3)/\sqrt3$ with \mbox{$\sigma_1\sigma_2\sigma_3=+1$}.
Here $P>0$ and the radius shrinks: these are the toy's incoming half-lines. But nearby directions slide
\emph{away}, because downhill flow leaves a maximum.
\item Four \emph{minima}, with $\sigma_1\sigma_2\sigma_3=-1$. Nearby directions slide toward them, but
here $P<0$ and the radius grows.
\item Six \emph{axes}, $\omega=\pm e_k$ (unit vectors along the coordinate axes), where $P=0$. They are saddles of $P$ on the sphere, so nearby
directions leave along one direction on the sphere.
\end{itemize}
Every critical direction has an escape route, either in angle or in radius. Being trapped near any of
them means sitting on a thin set with no component along the escape route, and thin sets have zero
volume. This is where the product matters, not the dimension: a cubic with a local minimum of positive value
on the sphere would trap a whole cone of directions, and with it a positive volume.

\paragraph*{The full slow flow.} This picture survives everything Eq.~\eqref{eq:reduced} adds to the
toy. A general mass matrix turns the sphere into an ellipsoid; each of the eight sign sectors still
contains one extremum and the six axis directions remain saddles, so there are still $14$ critical
directions with the same escape routes (Appendix~\ref{app:cubic}). The remainder $O(|x|^3)$ adds only $O(r)$ to the sliding motion, which fades
as the trajectory closes in. Two subtleties need care: a trajectory might approach the saddle while its
direction keeps wandering, and along the axes the radial motion vanishes to leading order.
Appendix~\ref{app:cubic} handles both and proves:

\begin{proposition}[Product-cubic saddles]\label{prop:cubic}
Let $S$ be a constant symmetric positive definite $3\times3$ matrix, and let
$F(x)=-S\nabla(x_1x_2x_3)+O(|x|^3)$ be four times continuously differentiable near $0$. Then the
initial conditions whose trajectories under $\dot x=F(x)$ converge to $0$ while staying near it form a
set of zero volume.
\end{proposition}

Equation~\eqref{eq:reduced} has exactly this form, with $S=4m\,M^{-1}$ (the mass matrix is positive
definite, and the remainder is smooth enough; Appendix~\ref{app:center}). So in three dimensions the
local basin of every unsynchronized flat square state, the initial conditions that reach it while
staying nearby, has zero volume. But those three dimensions are only a thin slice of
phase space.

\section{Square-state basins have zero volume in the full phase space}\label{sec:lift}

The slice is the three-dimensional center manifold. The full space of phases, modulo common rotation,
has $n-1$ dimensions. Zero volume on the slice must become zero volume in the full space. It does, and
that completes the proof.

\paragraph*{Shadowing.} The other $n-4$ directions are stiff. Picture them as fibers hanging off
the center manifold [Fig.~\ref{fig:slow}(b)]: a nearby trajectory falls quickly down its fiber and then
rides along with a \emph{shadow} on the manifold, exponentially closely. So an initial condition
converges to the square state only if its shadow does. Assigning each initial condition its shadow is
a $C^1$ submersion that collapses the fibers, and such a map pulls zero-volume sets back to zero-volume sets.
Think of a plane projected onto a line: a single point on the line pulls back to a whole vertical
line, which still has zero area. So zero volume on the manifold becomes zero volume in the full
space. A trajectory that converges must eventually come close. Those that arrive late started as
backward images of the nearby set, and the flow, run forward or backward, never turns a zero-volume
set into a positive one (Appendix~\ref{app:lift}).

\paragraph*{Proof of Theorem~\ref{thm:main} in words.} Every trajectory converges to one equilibrium.
Ordinary saddles attract zero volume. By Proposition~\ref{prop:psd}, every other unsynchronized endpoint
is a flat square state, and there are finitely many of them, at most $4^{n-1}$ up to common rotation.
Each attracts zero volume, by Sec.~\ref{sec:three}, Proposition~\ref{prop:cubic} and shadowing. A finite
union of zero-volume sets, plus the zero-volume set attracted by ordinary saddles, has zero volume, and
every other initial condition synchronizes (Appendix~\ref{app:assembly}). Methods describes how each
input was checked.

\paragraph*{Seeing it happen.} The smallest example, the four-cycle (four oscillators in a ring), lets
us watch the whole mechanism with no approximation. It has $n=4$ and $\delta=2$,
so $\widehat\mu=3/4$ and Theorem~\ref{thm:main} applies. Its splay state, with phases a quarter turn apart
in order around the ring, is $C_4$ with one oscillator per group and $m=1$. There are no stiff directions
at all: the rigid coordinates of Eq.~\eqref{eq:xdef} describe every state, and Eq.~\eqref{eq:product} is
the exact energy everywhere. So the four-cycle is a product flow with no approximation,
\begin{align}
\dot x_1&=-2\cos x_1\sin x_2\sin x_3,\nonumber\\
\dot x_2&=-2\sin x_1\cos x_2\sin x_3,\label{eq:ring}\\
\dot x_3&=-4\sin x_1\sin x_2\cos x_3,\nonumber
\end{align}
with $M=\mathrm{diag}(2,2,1)$. The axes are the familiar lines of equilibria of the four-cycle in which
a pair of opposite oscillators is antiphase; near the origin, every other point on these axes is an ordinary saddle.

A trajectory that starts near an incoming curve rides in like $\dot x=-x^2$, lingers, then slides
off; the sphere picture predicts when. Figure~\ref{fig:ring} tests this on the full equations. We found a point on one incoming curve by
running the flow backward from a point very close to $C_4$ (backward in time, the sliding motion attracts
onto the incoming curve), then displaced it sideways by a distance $\epsilon$. Such trajectories approach
$C_4$ as $1/t$, exactly as for $\dot x=-x^2$, but only for a while: the sideways error grows, and the
trajectory slides off and synchronizes. Equations~\eqref{eq:radial}--\eqref{eq:angular} predict how long
this takes. In the rescaled coordinates $(\sqrt2x_1,\sqrt2x_2,x_3)$ the leading four-cycle flow is the
isotropic toy of Eq.~\eqref{eq:toy}, up to a constant factor. There, measured in the slow time
$\int r\,\dd t$, along the incoming direction the radius shrinks at rate $3P_*$, where $P_*$ is the value
of $P$ there, while the angular error grows at rate $6P_*$. So the
error grows like $\epsilon/r^2$, the trajectory escapes when $r\sim\epsilon^{1/2}$, and since
$r\propto1/t$ this happens at $t\sim\epsilon^{-1/2}$. Both scalings are seen in Fig.~\ref{fig:ring}(b).

\section{Discussion}\label{sec:discussion}

\paragraph*{What changed.} The title of Ref.~\onlinecite{KST2021} promised that sufficiently dense
networks are \emph{globally synchronizing}, and proved it from connectivity $3/4$. We have shown that
almost every initial condition synchronizes at augmented degree $\widehat\mu\ge0.717$, so the static and
dynamical thresholds share the window of Eq.~\eqref{eq:window}. The flat saddles that survive at this
density are slow but not sticky: they delay trajectories without attracting a positive volume of initial conditions.

\begin{figure}[t]
\begin{conjbox}[before upper={\leftskip=0pt\rightskip=0pt\parfillskip=0pt plus 1fil\parindent=0pt}]
The critical connectivity is
\begin{equation}
\mu_c=\mu_0=\frac{4+2q_*}{7+q_*}=0.6929077\ldots,
\label{eq:mu0}
\end{equation}
where $q_*\approx0.6506$ is the unique root in $(0,1)$ of
\begin{multline}
9q^8+72q^7+288q^6+448q^5+470q^4\\
+88q^3-208q^2-128q-15=0.
\label{eq:qstar}
\end{multline}
\end{conjbox}
\end{figure}

\paragraph*{How the bound transfers.} The value $0.717$ enters only through the companion's exclusion of
flat states with $D_4>0$. The dynamics at $D_4=0$ needs only $\widehat\mu>0.7$. So if a future static argument excludes flat states with $D_4>0$ at any lower augmented degree strictly
above $0.7$, the dynamical bound follows it automatically.

\paragraph*{At $\widehat\mu\le0.7$.} The companion paper conjectures that the lower end of the window is the
truth, $\mu_c=\mu_0=0.6929\ldots$ (box; $q_*$ is a limiting link density of the states of
Ref.~\onlinecite{OKeeffeLB}). If so, the threshold lies below $0.7$, and our argument stops at augmented degree $\widehat\mu=0.7$. There a
group of a square state need not be connected internally; a group that splits adds neutral directions,
and the energy along them need not be a product of three coordinates. Whether $\mu_g=\mu_c$ may come
down to the dynamics near these more degenerate states.

Kassabov, Strogatz and Townsend showed that sufficiently dense networks are globally synchronizing. We
now know that ``sufficiently dense'' begins somewhere between $0.6929$ and $0.717$, for the energy
landscape and for the dynamics alike.

\section*{Methods}
\subsection*{Use of AI tools}
AI agents (GPT-6.1-sol, GPT-6.2-sol and GPT-6.2-astra, OpenAI, via Codex; Grok~4.7, xAI; Claude Opus~5.5,
Anthropic), with guidance from the author, did much of this work. They developed the proofs of the
dynamical steps, audited them adversarially in separate sessions, wrote the exact-arithmetic controls,
and drafted the manuscript and figures. The author chose the problem, set the standard of evidence,
decided which results to trust and edited the text, and takes full responsibility for the content.

\subsection*{Verification}
Theorem~\ref{thm:main} rests on two kinds of input. Proposition~\ref{prop:psd} follows from Theorems~2
and~3 of the companion paper~\cite{OKeeffeUB}, which rest on 310 exact rational certificates for the far
region and 6486 boxes covering the near region; their exact tests were rechecked by independently written
programs and audited by two families of AI models. The dynamical steps are proved in full in the
Appendixes, and each step, together with the transfer to $0.717$, was audited adversarially in sessions
separate from those that wrote it, by GPT and Grok models. The
identities of Sec.~\ref{sec:three} (the product energy, the mass matrix and the leading term of the
reduced field) are checked in exact symbolic arithmetic on the four-cycle and on an irregular graph with
unequal groups (Supplementary Material). No part of the proof has been formalized in a proof assistant.

\subsection*{Simulations}
Figure~\ref{fig:ring} integrates Eq.~\eqref{eq:kuramoto} on the four-cycle with fourth-order
Runge--Kutta. While the order parameter $|n^{-1}\sum_je^{i\theta_j}|$ is below $0.5$ the step is
$\min(h_0/|x|,0.2)$, so that each step moves the state by a small fraction of its distance $|x|$ from
$C_4$; afterwards it is $0.05$. We use $h_0=0.01$ to construct the incoming curve (backward in time) and
$h_0=0.02$ otherwise.
The figure scripts are in the Supplementary Material.

\section*{Data availability}
The figure scripts, their numerical output, and the exact-arithmetic controls for the square-state
identities are available in the Supplementary Material. The
certificates for Proposition~\ref{prop:psd}, from Ref.~\onlinecite{OKeeffeUB}, are available from the author upon request.

\section*{Author Declarations}
\subsection*{Conflict of Interest}
The author has no conflicts to disclose.

\appendix

\section*{Overview of the Appendixes}

\begin{figure}[t]
\centering
\includegraphics[width=\columnwidth]{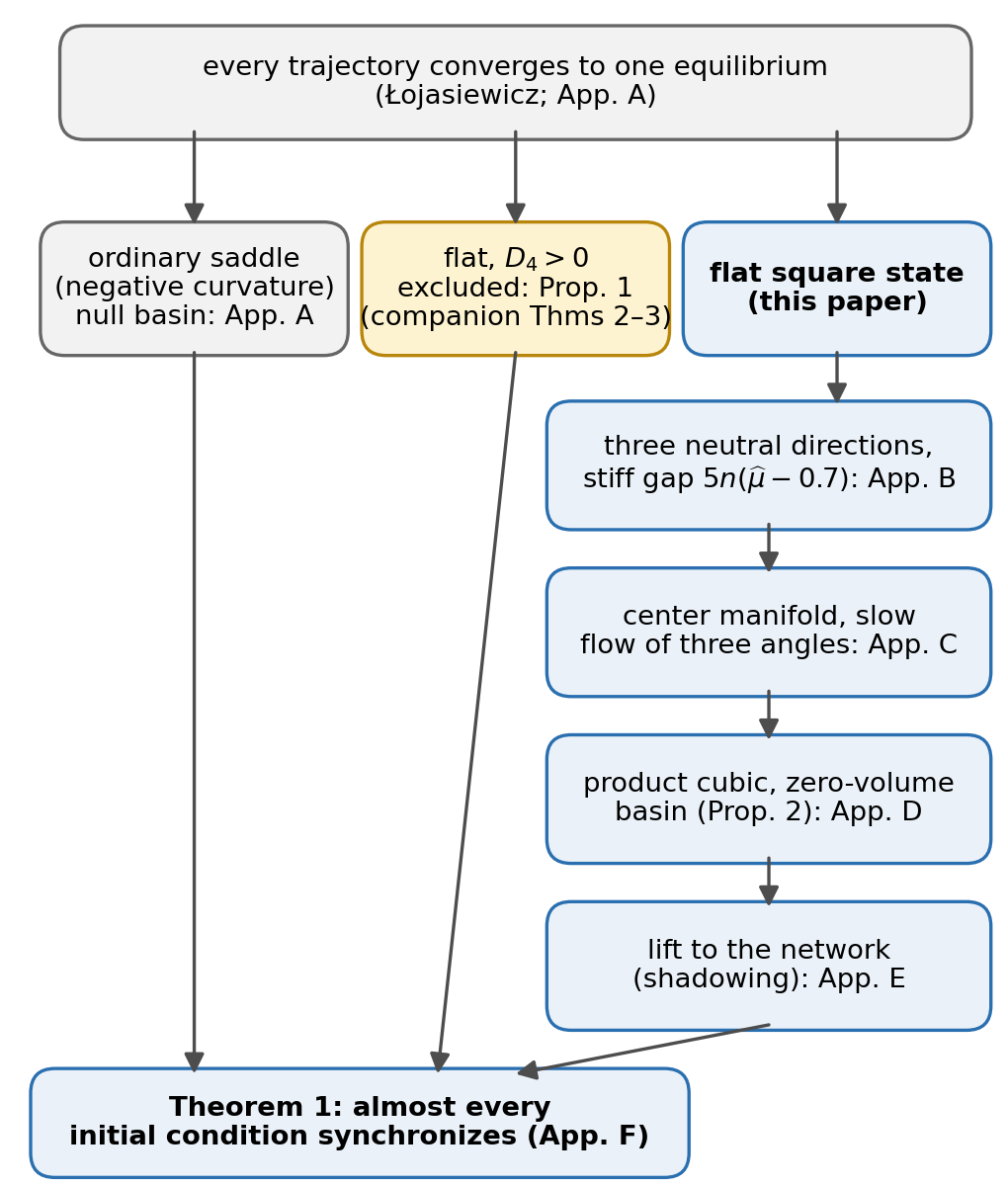}
\caption{How the Appendixes fit together, for $\widehat\mu\ge0.717$. Every trajectory ends at one
equilibrium, and there are three candidate kinds of unsynchronized endpoint. The left two are disposed of by Appendix~\ref{app:saddles} and by the
companion paper~\cite{OKeeffeUB}. The new work is the right-hand chain, which shows that each flat square
state attracts a set of zero volume.}
\label{fig:roadmap}
\end{figure}

The Appendixes prove Theorem~\ref{thm:main}. Figure~\ref{fig:roadmap} shows how they fit together.
Appendix~\ref{app:saddles} contains standard facts about gradient flows, included to keep the paper
self-contained. Appendixes~\ref{app:square}--\ref{app:lift} are the new part and follow the chain on the
right of the figure. Appendix~\ref{app:assembly} puts everything together.

Throughout, we work modulo common rotation: phase configurations that differ by a common rotation are
identified. The result is a flat compact torus $\mathcal T$ of dimension $n-1$, which we represent locally
by displacements with $\sum_j\theta_j=0$. On $\mathcal T$ the energy $V$
is analytic and Eq.~\eqref{eq:kuramoto} is its negative gradient, the flow exists for all times, and each
time-$t$ map $\phi_t$ is a smooth diffeomorphism. ``Volume'' means Lebesgue measure; a set of zero volume
is called \emph{null}. Two facts about null sets are used repeatedly: a countable union of null sets is
null, and a smooth diffeomorphism, in particular $\phi_{-t}$, maps null sets to null sets.

\section{Convergence and ordinary saddles}\label{app:saddles}

This appendix proves the two facts used in Sec.~\ref{sec:where}: every trajectory converges to a single
equilibrium, and the equilibria with a negative curvature together capture a null set. For $n=1$ there is
nothing to prove.

\paragraph*{Step 1: every trajectory converges.} Let $\theta(t)$ be a trajectory. Its energy
$V(\theta(t))$ decreases to a limit $\ell$, and since $\mathcal T$ is compact the trajectory has an
accumulation point $p$. This point is an equilibrium: if $\nabla V(p)\ne0$, each visit near $p$ would lower
$V$ by a fixed amount, and infinitely many visits would drive $V$ to $-\infty$. Also $V(p)=\ell$.

Accumulating at an equilibrium is not yet converging, because equilibria need not be isolated and the
trajectory could drift along a family of them. Łojasiewicz's inequality for analytic
functions~\cite{Lojasiewicz1963,KMP2000} rules this out. It gives a ball around $p$ and constants $c>0$ and $\alpha<1$ such
that $|\nabla V|\ge c|V-\ell|^\alpha$ in the ball. If $V=\ell$ at some finite time, the trajectory is
stationary from then on. Otherwise $V>\ell$, and while the trajectory is in the ball,
\[
-\frac{\dd}{\dd t}(V-\ell)^{1-\alpha}=(1-\alpha)(V-\ell)^{-\alpha}|\nabla V|^2\ge c(1-\alpha)|\dot\theta|.
\]
Integrating, the length of path it travels before any exit from the ball is at most
$(V-\ell)^{1-\alpha}/[c(1-\alpha)]$. Since $V\to\ell$, choose a late visit to the half-radius ball at which
this bound is less than half the radius. Exit is then impossible, so the trajectory has finite length and converges to $p$.

\paragraph*{Step 2: ordinary saddles capture a null set.} Let $p$ be an equilibrium whose Hessian has a
negative eigenvalue. Linearized at $p$, the flow is $\dot u=-\mathrm{Hess}\,V(p)\,u$, which expands along
that eigenvector. Split the coordinates around $p$ into expanding ones, $u$, and the rest, $v$, which may
include zero modes. In a small enough ball $U_p$ around $p$ the cone argument of Appendix~\ref{app:cubic}
(Step 4) applies: if two trajectories differ by a vector with $|u|\ge|v|$, that difference stays in the cone
and its $u$ part grows exponentially, so the two cannot both stay in $U_p$ forever. Hence any two points
whose trajectories stay in $U_p$ forever differ by a vector with $|u|<|v|$. The set of such points is
therefore the graph of a Lipschitz function of $v$, of lower dimension than $\mathcal T$, and is null.

To pass from one saddle to all of them, cover the set of ordinary saddles by countably many balls $U_p$
(possible because $\mathcal T$ has a countable basis of open sets). A trajectory converging to a saddle
inside some $U_p$ eventually stays in $U_p$, so at some integer time $N$ it is in the null set $W_p$ of
points that stay in $U_p$ forever. Its initial point therefore lies in
$\bigcup_p\bigcup_{N\ge0}\phi_{-N}(W_p)$, a countable union of null sets, which is
null~\cite{PanageasPiliouras2017}.

\paragraph*{Step 3: back to the full torus.} The projection from the full torus to $\mathcal T$ is locally
a product with the circle of common rotations, so null sets on $\mathcal T$ lift to null sets on the full
torus. The velocity $\dot\theta$ is orthogonal to common rotation and has the same length as its projection,
so finite length on $\mathcal T$ also gives convergence of the phases themselves.

\section{Square states: structure and spectral gap}\label{app:square}

This appendix proves the facts about flat square states used in Sec.~\ref{sec:three}. The picture is four
rigid blocks. Flatness forbids links between opposite blocks, and torque balance makes the four adjacent
link counts equal. Density then makes every block small but internally well connected, which is what
gives the spectral gap. Let $\theta$ be an
unsynchronized flat equilibrium with every phase at a corner $\theta_*+k\pi/2$, let $B_j$ be the group at
corner $j$ with $n_j$ oscillators, and assume $\widehat\mu>0.7$. Put $\eta=1-\widehat\mu$, the largest
fraction of the network that any oscillator can fail to be linked to (counting itself as linked). Write
$e(B_i,B_j)$ for the number of links between two groups, and $X_j=n_j/n$ for the fraction of oscillators in
group $j$. Indices are taken modulo $4$.

\paragraph*{Step 1: no opposite links, equal adjacent counts.} Rotate the two adjacent groups $B_j$ and
$B_{j+1}$ rigidly by the same small angle. Links inside the pair and links to the other two groups at right
angles cost nothing at second order, but the opposite links from $B_j$ to $B_{j+2}$ and from $B_{j+1}$ to
$B_{j+3}$ sit at $\cos\pi=-1$ and lower the energy. Formally, the Hessian quadratic form at the indicator
vector of $B_j\cup B_{j+1}$ equals $-e(B_j,B_{j+2})-e(B_{j+1},B_{j+3})$. Flatness makes this nonnegative, so
both opposite counts vanish.

Next, torque balance. An oscillator $i\in B_j$ is pulled by its $k_i^+$ neighbors in $B_{j+1}$ with
$\sin(\pi/2)=1$ and by its $k_i^-$ neighbors in $B_{j-1}$ with $\sin(-\pi/2)=-1$, so its torque is
$k_i^+-k_i^-$. Equilibrium gives $k_i^+=k_i^-\equiv k_i$. Summing over $B_j$ gives
$e(B_j,B_{j+1})=e(B_{j-1},B_j)$, so all four adjacent counts are equal; call them $m$.

Finally, $m>0$. Every connected component of the graph contains a vertex and its $\delta$ neighbors, so it
has at least $\delta+1=\widehat\mu n>n/2$ vertices; two such components cannot coexist, so the graph is
connected. If $m=0$ no link would join different groups, so all oscillators would lie in one group, which
is sync. Hence $m>0$, and every group is occupied.

\paragraph*{Step 2: group sizes.} Since nobody in the opposite group links to a group, the group must be
small; since everybody needs many neighbors, no group can be tiny. An oscillator in $B_{j+2}$ has no neighbor in $B_j$, so it misses all
$n_j$ of them, and
\begin{equation}
n_j\le n-(\delta+1)=\eta n.
\label{eq:Bupper}
\end{equation}
For a lower bound, count the neighbors of $i\in B_j$, plus $i$ itself. They lie in its own group, at most
$n_j$ of them, or among its $2k_i$ neighbors in the adjacent groups. Since $k_i\le n_{j\pm1}$,
\[
\delta+1\le n_j+2n_{j\pm1}\le\eta n+2n_{j\pm1},
\]
which gives $X_{j\pm1}\ge(\widehat\mu-\eta)/2=\widehat\mu-\tfrac12$. So every group holds between
$\widehat\mu-\tfrac12$ and $1-\widehat\mu$ of the oscillators; at
$\widehat\mu=0.717$ all four fractions lie in $[0.217,0.283]$.

\paragraph*{Step 3: each group is connected internally.} We show that each oscillator, together with its
neighbors in its own group, covers more than half of that group; then any two oscillators of a group are linked or share a neighbor. Let $\delta_i^{\rm in}$ be the number of neighbors
of $i\in B_j$ inside $B_j$. Its neighbors outside $B_j$ number $2k_i\le n_{j+1}+n_{j-1}$, so
\[
\delta_i^{\rm in}+1\ge\delta+1-n_{j+1}-n_{j-1}=n_j+n_{j+2}-\eta n.
\]
Subtracting $n_j/2$ and using the lower bound of Step~2 for $X_{j}$ and $X_{j+2}$,
\begin{align}
\delta_i^{\rm in}+1-\frac{n_j}{2}&\ge n\Bigl(\frac{X_j}{2}+X_{j+2}-\eta \Bigr)\nonumber\\
&\ge n\Bigl[\frac32\Bigl(\widehat\mu-\frac12\Bigr)-(1-\widehat\mu)\Bigr]\nonumber\\
&=\frac52\,n(\widehat\mu-0.7).
\label{eq:excess}
\end{align}
So for $\widehat\mu>0.7$ each oscillator, together with its neighbors in its own group, covers more than
half of that group. For any two oscillators of $B_j$ these two sets intersect, so the two are
either linked or have a common neighbor in $B_j$. The group is therefore connected, with internal distance at
most two.

\paragraph*{Step 4: spectral gap.} The strict excess above half gives a positive spectral gap: the Laplacian of the complete
graph on $n_j$ vertices has all its nonzero eigenvalues equal to $n_j$, and deleting links lowers them by
at most twice the largest missing degree. At the square state, links inside a group have $\cos0=1$ and links
between adjacent groups have $\cos(\pi/2)=0$, so the Hessian is the direct sum of the four group Laplacians
$L_j$. Write $L_j$ as the Laplacian of the complete graph on $B_j$ minus the Laplacian $L_j^{\rm miss}$ of the
links missing from it. On vectors with zero sum over $B_j$ the first is $n_jI$. The second has norm at most
twice the largest missing degree, by $(v_i-v_k)^2\le2v_i^2+2v_k^2$, and the missing degree of $i$ is
$n_j-(\delta_i^{\rm in}+1)\le n_j/2-\tfrac52n(\widehat\mu-0.7)$ by Eq.~\eqref{eq:excess}. Hence
\[
L_j\ge n_j-2\Bigl[\frac{n_j}{2}-\frac52n(\widehat\mu-0.7)\Bigr]=5n(\widehat\mu-0.7)
\]
on zero-sum vectors. (A group with one oscillator has no zero-sum vectors and needs no bound.) The Hessian
kernel is spanned by the four group indicators. On the rotation quotient there remain three zero modes and
$n-4$ eigenvalues at least $5n(\widehat\mu-0.7)$, which is $0.085\,n$ at $\widehat\mu=0.717$.

\paragraph*{Step 5: rigid coordinates and mass matrix.} Finally, we build the coordinates $x$ of
Sec.~\ref{sec:three} and check that they are honest coordinates, with an invertible mass matrix. Shift the four groups rigidly by
\[
(0,\;x_1-x_2+x_3,\;2x_1,\;x_1+x_2+x_3)
\]
and subtract the mean shift over all $n$ oscillators; this defines the $n\times3$ matrix $J$ with rigid
displacement $Jx$. The gaps $d_j$ are the differences of consecutive shifts, and the three sums
$d_0+d_1$, $d_1+d_2$, $d_0+d_2$ recover $2x$, so $J$ is injective and the mass matrix $M=J^{\mathsf T}J$
of Eq.~\eqref{eq:mass} is positive definite. For four equal groups the centered rows are
$(-1,0,-\tfrac12)$, $(0,-1,\tfrac12)$, $(1,0,-\tfrac12)$, $(0,1,\tfrac12)$, giving
$M=(n/4)\,\mathrm{diag}(2,2,1)$; unequal groups give off-diagonal entries. The identity
Eq.~\eqref{eq:product} holds exactly on the rigid subspace.

\section{The center manifold and the reduced field}\label{app:center}

\begin{figure*}[t]
\centering
\includegraphics[width=0.8\textwidth]{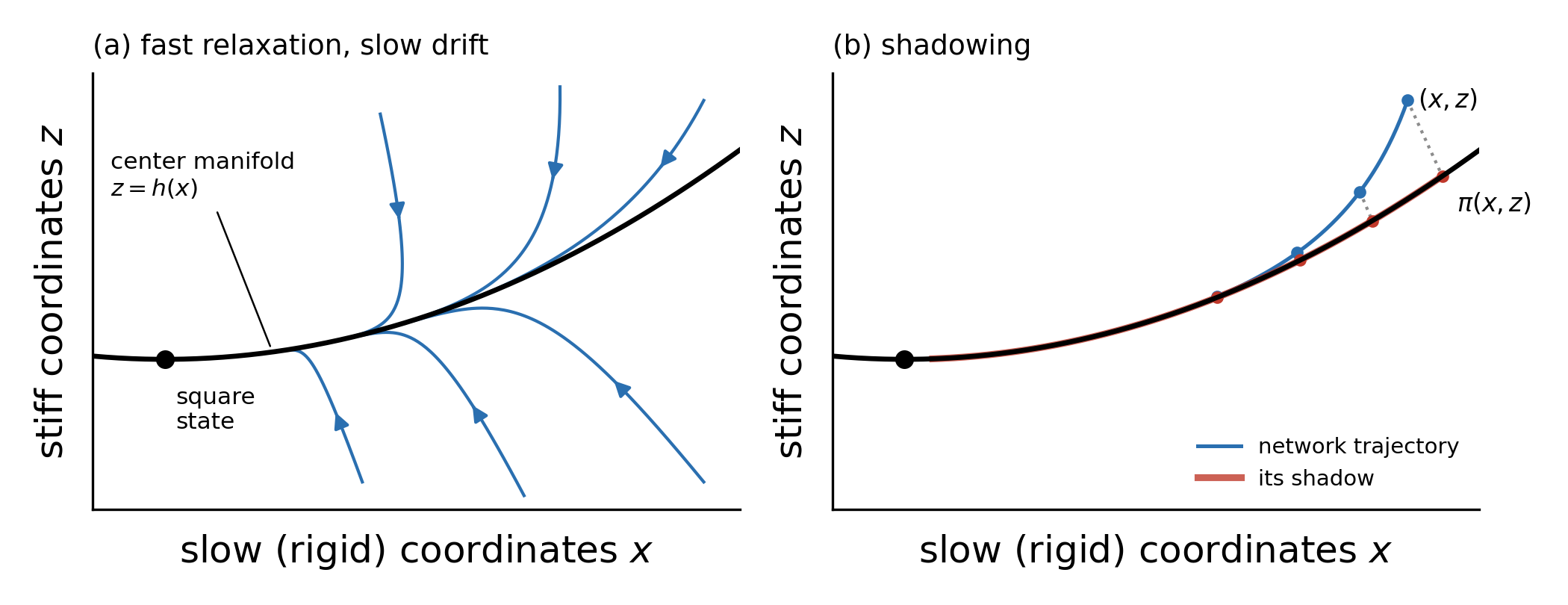}
\caption{Cartoon of Appendixes~\ref{app:center} and~\ref{app:lift}, with one slow and one stiff direction.
The real problem has three slow and $n-4$ stiff directions. (a) Near a square state (black dot),
deformations of the groups (stiff coordinates $z$) decay rapidly toward the center manifold $z=h(x)$ (black
curve), while the slow motion proceeds along it. (b) A nearby trajectory (blue) and its \emph{shadow} (red),
a trajectory on the center manifold whose distance from it decays exponentially for as long as both stay
near the square state; points at equal times are joined by dotted lines. The map $\pi$ sends an initial
condition to the starting point of its shadow.}
\label{fig:slow}
\end{figure*}

Near a square state the motion has two time scales [Fig.~\ref{fig:slow}(a)]. Deformations of the groups
are stiff: at the square state their linearized decay rates are at least $5n(\widehat\mu-0.7)$
(Appendix~\ref{app:square}), and nearby, deviations from the center manifold still decay exponentially
while the manifold itself carries the slow motion. Rigid
motions of the groups are slow: the force along them is quadratic in the displacement,
Eq.~\eqref{eq:reduced}. Center-manifold theory makes ``the stiff variables follow the slow ones'' precise.

\paragraph*{Setup.} Near the square state, write a displacement in the rotation quotient as $Jx+z$, where
$Jx$ is a rigid motion and $z$ has zero mean on every group. The two subspaces are orthogonal. The Hessian
vanishes on the first and equals a positive matrix $K\ge5n(\widehat\mu-0.7)$ on the second, and the flow
reads
\[
\dot x=f(x,z),\qquad \dot z=-Kz+g(x,z),
\]
where $f$, $g$ and their first derivatives vanish at the origin.

\paragraph*{Existence.} Center manifolds are local, while the cleanest persistence theorem is global. So
we modify the flow far from the square state, which changes nothing nearby, and apply the global theorem.
We need a center manifold with five continuous derivatives, because the blow-up
of Appendix~\ref{app:cubic} differentiates its reduced field. To get one, rescale both coordinates by a
small $\varepsilon$, cut off the rescaled nonlinear terms outside a fixed ball, and extend the three $x$
coordinates periodically; none of this changes the flow near the square state. The result is a small perturbation, in any fixed $C^k$ norm (derivatives up to order $k$), of the decoupled flow $(\dot x,\dot z)=(0,-Kz)$ on
a three-torus times $\R^{n-4}$. For the decoupled flow the torus $z=0$ is invariant, has trivial tangent
dynamics, and attracts at rate $K$. Fenichel's theorem~\cite{Fenichel1971,EKR2018} says that an invariant manifold
whose normal contraction dominates its tangential motion persists under small perturbations, here as a $C^5$ invariant graph $z=h(x)$.
The square state is an equilibrium and lies on the graph: a stationary point off the graph would keep a
fixed positive distance from it, contradicting the exponential contraction of that distance. Invariance at the origin gives $K\,Dh(0)=0$, so $h(x)=O(|x|^2)$: the center manifold is tangent
to the rigid moves.

\paragraph*{Reduced field.} On the center manifold the deformations are slaved to the rigid motion,
$z=h(x)$. Substituting gives the slow flow, and the only thing to check is that the slaving changes the
energy too late, at fourth order, to affect the cubic. On the graph the motion is the gradient flow of $V(Jx+h(x))$ in the induced
metric $M+Dh^{\mathsf T}Dh=M+O(|x|^2)$. Restricting to the graph changes the rigid energy only at fourth
order. Indeed, $V(Jx+h)-V(Jx)=\nabla_zV(Jx)\cdot h+O(|h|^2)$, and $\nabla_zV(Jx)=O(|x|^2)$ because the rigid
moves are zero modes of the Hessian, so the mixed second derivatives vanish at the square state; with
$h=O(|x|^2)$ both terms are $O(|x|^4)$. Hence
\[
\dot x=-4m\,M^{-1}\nabla(x_1x_2x_3)+O(|x|^3),
\]
which is Eq.~\eqref{eq:reduced}. The matrix $S=4mM^{-1}$ is symmetric positive definite. The reduced field
is the linear center projection of the analytic flow evaluated on the $C^5$ graph, so it is $C^5$, more
than the $C^4$ needed in Proposition~\ref{prop:cubic}. If $a_2(x)$ is the quadratic part of $\nabla_zV(Jx)$, invariance
gives $h=-K^{-1}a_2+O(|x|^3)$, so the fourth-order correction to the energy is
$-\tfrac12a_2^{\mathsf T}K^{-1}a_2\le0$. It may be nonzero; Proposition~\ref{prop:cubic} allows it.

\section{Proof of Proposition~\ref{prop:cubic}}\label{app:cubic}

The idea is the one of Sec.~\ref{sec:product}: separate distance from direction, find where directions can
end up, and show that each such place has an escape route. The work is in making this robust to the mass
matrix and the remainder. Think of a magnifying glass whose power grows as the trajectory approaches
the saddle: under it the origin becomes a whole surface of directions, and the question becomes which
directions a trajectory can settle on. Let $W=S^{-1}$, measure lengths by $|v|_W^2=v^{\mathsf T}Wv$, and write
$P=x_1x_2x_3$.

\paragraph*{Step 1: magnify the origin into a surface of directions (blow-up).} Write $x=r\omega$ with $r=|x|_W$ and $\omega$ on the ellipsoid
$\mathcal E=\{|\omega|_W=1\}$, the analogue of the unit sphere. Taylor's formula with integral remainder
gives $F(r\omega)=r^2[-S\nabla P(\omega)+rE(r,\omega)]$, with $E$ continuously differentiable for $r$ in an
interval around $0$. Euler's identity for the cubic, $\omega\cdot\nabla P(\omega)=3P(\omega)$, then gives
$\dot r=r^2[-3P(\omega)+rE_r]$ with $E_r=\langle\omega,E\rangle_W$, as in Eq.~\eqref{eq:radial}.

A nonzero trajectory converging to $0$ never reaches it in finite time, and eventually $|\dot r|\le Cr^2$,
so the slow time $\tau=\int r\,\dd t$ tends to infinity. Write a prime for $\dd/\dd\tau$,
$\langle u,v\rangle_W=u^{\mathsf T}Wv$, and $\mathrm{grad}_{\mathcal E}$ for the gradient along the ellipsoid in
this metric. In the slow time the motion is
\begin{align}
r'&=r\,[-3P(\omega)+rE_r],\nonumber\\
\omega'&=-\mathrm{grad}_{\mathcal E}P(\omega)+r\,(E-E_r\omega),
\label{eq:blowup}
\end{align}
a $C^1$ vector field on $[-r_0,r_0]\times\mathcal E$. On the physical half $r\ge0$, the boundary $r=0$ is
invariant and carries the negative gradient flow of $P$ on the ellipsoid in the metric $W$, the analogue of Eq.~\eqref{eq:angular}. Converging
to the saddle now means approaching this boundary, and since the slow clock $\tau$ runs forever, the
direction has unlimited time to slide.

\paragraph*{Step 2: the 14 critical directions.} These are the maxima, minima and axes of
Sec.~\ref{sec:product} and Fig.~\ref{fig:cubic}, now on an ellipsoid; at each one either the radius
grows or the direction is pushed away. A direction stops sliding where $\nabla P=3PW\omega$.

\emph{Six axis points}, where $P=0$. These are $\omega$ along $\pm e_k$. For a tangent vector $v$ ($\omega^{\mathsf T}Wv=0$), the Hessian quadratic
form of $P$ there is $2\omega_iv_jv_k$ ($i$ the axis, $j,k$ the other two), which is indefinite.

\emph{One point in each of the eight octants}, where $P\ne0$. On the closed ellipsoid ball in each octant, $|P|$
attains a positive maximum away from the coordinate planes, necessarily on the ellipsoid. At any critical
point $\omega$ in the octant, $\nabla\log|P|=3W\omega$. For any other point $\eta$ of that octant of the
ball, $\omega^{\mathsf T}W\eta\le1$, and since $\log|P|$ is strictly concave on the octant,
$\log|P(\eta)|<\log|P(\omega)|+\nabla\log|P(\omega)|\cdot(\eta-\omega)\le\log|P(\omega)|$. So the critical
point is the unique maximizer, and there is exactly one per octant.
On the same tangent vectors the Hessian quadratic form there is $-P[\sum_i(v_i/\omega_i)^2+3|v|_W^2]$.

Reading off the linearization of the blown-up field: at the four points with $P>0$ both angular eigenvalues
expand and the radial one, $-3P$, contracts; at the four with $P<0$ the radial one, $-3P>0$, expands; at the
six axis points one angular eigenvalue expands and the radial one vanishes. In every case the linearization
is real and diagonalizable and has at least one positive eigenvalue, an escape route.

\paragraph*{Step 3: a single limiting direction.} Could a trajectory approach the saddle while its
direction keeps circling forever? No: the direction slides downhill on $P$. Away from the finitely many
critical levels the downhill term eventually dominates the vanishing remainder, so the direction cannot
climb back up across a fixed level band infinitely often. In detail, along a trajectory with $r(\tau)\to0$,
\[
\frac{\dd}{\dd\tau}P(\omega)=-|\mathrm{grad}_{\mathcal E}P|_W^2+O(r).
\]
Suppose $P(\omega(\tau))$ had distinct $\liminf$ and $\limsup$. Pick a subinterval between them that
contains none of the finitely many critical values. On it the gradient is bounded below, so late in the
motion $P(\omega)$ can only decrease while it is in this subinterval and cannot cross it upward infinitely
often, a contradiction. So $P(\omega)$ converges. The limit set of $(r,\omega)$ is connected, lies in $r=0$,
and is invariant under the boundary flow. $P$ is constant on it, and since the boundary flow has
$P'=-|\mathrm{grad}_{\mathcal E}P|_W^2$, every point in it is critical. A connected subset of the finite
critical set is a single point: one of the 14.

\paragraph*{Step 4: the trapped set is thin.} Think of a ball on a ridge: only starts exactly on the
crest stay, and any sideways offset grows. In the same way, differences dominated by the expanding
coordinates grow, so trapped points must form a possibly curved graph over the nonexpanding coordinates. Near that boundary equilibrium, take eigen-coordinates and
split them into expanding ones, $u$, and nonexpanding ones, $v$. Let $\lambda>0$ be the smallest positive
eigenvalue, and choose a ball on which the nonlinear part has Lipschitz constant
$\varepsilon<\lambda/(4\sqrt2)$. For the difference of two trajectories with $|u|\ge|v|$,
\[
\tfrac12(|u|^2)'\ge(\lambda-\sqrt2\varepsilon)|u|^2,\qquad \tfrac12(|v|^2)'\le\sqrt2\varepsilon|u||v|,
\]
so the cone $|u|\ge|v|$ is invariant and $|u|$ grows exponentially inside it. Two points that both stay in
the ball forever must therefore differ by a vector with $|u|<|v|$. The trapped set is thus a Lipschitz graph
over the $v$ coordinates, of dimension at most two, and is null. This includes the axis points, where the
radial eigenvalue is zero but an angular one expands.

\paragraph*{Step 5: conclusion.} In words: every trajectory that reaches the saddle eventually enters
one of 14 small balls and stays there; each ball holds only a thin set, and countably many thin sets
are still thin. Formally, every nonzero trajectory of $\dot x=F(x)$ converging to $0$ has a
blown-up trajectory that converges to one of the 14 points and eventually stays in its ball, so it lies in a
countable union of integer-time preimages, under the blown-up flow in the slow time $\tau$, of the null sets
of Step~4. The origin itself is a single point. The blow-down map $(r,\omega)\mapsto r\omega$ is smooth
and preserves null sets.

\section{Shadowing: from the center manifold to the network}\label{app:lift}

Proposition~\ref{prop:cubic} says that only a null set of points on the center manifold flows into an
unsynchronized flat square state. We now show that the same holds in the whole network. The idea is in Fig.~\ref{fig:slow}(b). For a cut-off version of the flow, constructed below, every nearby
network trajectory has a shadow on the center manifold. The map $\pi$ from initial conditions to shadows is
a $C^1$ submersion near the square state, so preimages of null sets are null.

\paragraph*{Step 1: straighten the manifold.} We bend coordinates so that the slice becomes flat. Set $y=z-h(x)$, so the center manifold is $y=0$ and the flow
reads $\dot x=f(x,y)$, $\dot y=-\Lambda y+g(x,y)$, with $\Lambda\ge\lambda>0$ and $g(x,0)=0$. Cut off the nonlinear terms
so that their first derivatives are at most $\varepsilon<\lambda/8$ and their second derivatives are
bounded, leaving the field unchanged near zero. Let $\psi_t$ be the modified flow on the center manifold and
$(x_t,y_t)$ the full one.

\paragraph*{Step 2: the shadow map.} The shadow is found as a limit. At each time $t$, note the
trajectory's $x$ coordinate and run the slow flow backward to time zero. As $t$ grows these guesses settle down: the
stiff offset $y$ dies exponentially, and running the slow flow backward magnifies it only slowly, so
the corrections shrink exponentially and add up to a $C^1$ limit. Orbit tracking alone is not enough: to pull back null sets we need
the shadow map to be continuously differentiable, so we control its derivative too. Here $D$ is the
derivative with respect to the initial condition $(x_0,y_0)$, with operator norms. The stiff part decays, $|y_t|\le|y_0|e^{-(\lambda-\varepsilon)t}$. The
full flow stretches at most slowly, $|D(x_t,y_t)|\le e^{\varepsilon t}$, and because $D_xg(x,0)=0$ the stiff
part of the derivative decays too, $|Dy_t|\le Ce^{-(\lambda-2\varepsilon)t}$ on bounded sets. Run the center
flow backward from where the trajectory is at time $t$: $\pi_t=\psi_{-t}(x_t)$. Then
\begin{equation}
\partial_t\pi_t=D\psi_{-t}(x_t)\,[f(x_t,y_t)-f(x_t,0)].
\label{eq:shadow}
\end{equation}
With $|D\psi_{-t}|\le e^{\varepsilon t}$ and $|D^2\psi_{-t}|\le Cte^{2\varepsilon t}$, both this and its
derivative with respect to the initial data are bounded by $C(1+t)e^{-(\lambda-4\varepsilon)t}$, which is
integrable. So $\pi_t$ converges in $C^1$ to a map $\pi$, with $\pi(x,0)=x$, and the shadow $\psi_t(\pi)$
tracks $x_t$ exponentially.

\paragraph*{Step 3: null sets pull back to null sets.} Since $\pi(x,0)=x$, the map $(x,y)\mapsto(\pi(x,y),y)$
is a local $C^1$ diffeomorphism near the square state: $(\pi,y)$ are local product coordinates. In these
coordinates, Fubini's theorem shows that the preimage under $\pi$ of a null set on the center manifold is
null: a thin set of shadows, times all stiff offsets, is still thin, like a line in a plane.

\paragraph*{Step 4: trajectories that arrive late.} A network trajectory converging to the square state
eventually stays where the cut-off changes nothing, and its shadow converges to zero. The shadow eventually
enters the local center basin of Proposition~\ref{prop:cubic}. Integer-time preimages under $\psi_t$ cover
these late entries and give a null set on the center manifold; pulling back by $\pi$ gives a null set of
nearby network states; and integer-time preimages under the network flow cover trajectories that enter the
neighborhood later. This is the countable-union argument of Appendix~\ref{app:cubic}, Step~5. When $n=4$ there are no stiff
directions and $\pi$ is the identity.

\section{Proof of Theorem~\ref{thm:main}}\label{app:assembly}

For $n=1$ the result is immediate. We follow Fig.~\ref{fig:roadmap}.

\emph{Endpoints.} By Appendix~\ref{app:saddles}, every trajectory in $\mathcal T$ converges to one
equilibrium, and those converging to equilibria with a negative Hessian eigenvalue form a null set. Every
other unsynchronized limit is flat.

\emph{Flat states off the square.} At $\widehat\mu\ge0.717$, Proposition~\ref{prop:psd} combines four
steps of Ref.~\onlinecite{OKeeffeUB}. Aggregation (its Lemma~2) compresses an equilibrium into a
\emph{macrostate}: clusters of equal phase with their masses and link densities. The self-link step (its
Appendix~A) links each cluster to itself, just as each oscillator counts itself in $\widehat\mu$. Then its
Theorem~2 excludes flat macrostates with $D_4\ge\Delta=49/10^7$, and its Theorem~3 those with
$0<D_4\le\Delta$, so together they cover every $D_4>0$. The hypotheses match. Aggregation sums the
vertex masses $1/n$ within each equal-phase class, so it preserves $\rho_4$ and hence $D_4$. It uses only
zero torque and a positive semidefinite Hessian, which may be singular, and positive semidefiniteness on
the rotation quotient suffices because common rotation is a zero mode. The self-links leave phases and
masses unchanged and raise the macrostate degree to at least $\widehat\mu$.

\emph{Flat square states.} So every remaining unsynchronized limit is a square state with $m>0$. Fixing the
phase of one oscillator, there are at most $4^{n-1}$ of them in $\mathcal T$. Each has exactly three neutral
directions and the reduced field Eq.~\eqref{eq:reduced} (Appendixes~\ref{app:square}--\ref{app:center}),
hence a null local basin on its center manifold (Proposition~\ref{prop:cubic}), hence a null basin in
$\mathcal T$ (Appendix~\ref{app:lift}).

\emph{Conclusion.} The union of these finitely many null sets and the null set of Appendix~\ref{app:saddles}
is null, and it lifts to a null set on the full torus. Every other trajectory converges to the synchronized
state, which is a strict minimum in $\mathcal T$ because the graph is connected.


\begin{thebibliography}{99}
\bibitem{WSG2006} D.~A.~Wiley, S.~H.~Strogatz, and M.~Girvan, ``The size of the sync basin,'' Chaos \textbf{16}, 015103 (2006).
\bibitem{Taylor2012} R.~Taylor, ``There is no non-zero stable fixed point for dense networks in the homogeneous Kuramoto model,'' J. Phys. A: Math. Theor. \textbf{45}, 055102 (2012).
\bibitem{Ling2019} S.~Ling, R.~Xu, and A.~S.~Bandeira, ``On the landscape of synchronization networks: A perspective from nonconvex optimization,'' SIAM J. Optim. \textbf{29}, 1879 (2019).
\bibitem{LuSteinerberger2020} J.~Lu and S.~Steinerberger, ``Synchronization of Kuramoto oscillators in dense networks,'' Nonlinearity \textbf{33}, 5905 (2020).
\bibitem{TSS2020} A.~Townsend, M.~Stillman, and S.~H.~Strogatz, ``Dense networks that do not synchronize and sparse ones that do,'' Chaos \textbf{30}, 083142 (2020).
\bibitem{Yoneda2021} R.~Yoneda, T.~Tatsukawa, and J.~Teramae, ``The lower bound of the network connectivity guaranteeing in-phase synchronization,'' Chaos \textbf{31}, 063124 (2021).
\bibitem{Canale2022} E.~A.~Canale, ``From weighted to unweighted graphs in synchronizing graph theory,'' arXiv:2209.06362 (2022).
\bibitem{KST2021} M.~Kassabov, S.~H.~Strogatz, and A.~Townsend, ``Sufficiently dense Kuramoto networks are globally synchronizing,'' Chaos \textbf{31}, 073135 (2021).
\bibitem{AbsilKurdyka2006} P.-A.~Absil and K.~Kurdyka, ``On the stable equilibrium points of gradient systems,'' Syst. Control Lett. \textbf{55}, 573 (2006).
\bibitem{LZ2026} S.~Lepsveridze and S.~Zhang, ``Graphs with connectivity $3/4-\varepsilon$ are globally synchronizing,'' arXiv:2608.20010 (2026).
\bibitem{OKeeffeUB} K.~P.~O'Keeffe, ``Below 3/4: the critical connectivity of Kuramoto networks is at most 0.717,'' \BelowArXiv.
\bibitem{OKeeffeLB} K.~P.~O'Keeffe, ``Beyond 11/16: dense Kuramoto networks that resist synchrony,'' arXiv:2610.21271 (2026).
\bibitem{Lojasiewicz1963} S.~Łojasiewicz, ``Une propri\'et\'e topologique des sous-ensembles analytiques r\'eels,'' in \textit{Les \'Equations aux D\'eriv\'ees Partielles} (CNRS, Paris, 1963), p.~87.
\bibitem{KMP2000} K.~Kurdyka, T.~Mostowski, and A.~Parusi\'nski, ``Proof of the gradient conjecture of R.~Thom,'' Ann. Math. \textbf{152}, 763 (2000).
\bibitem{PanageasPiliouras2017} I.~Panageas and G.~Piliouras, ``Gradient descent only converges to minimizers: non-isolated critical points and invariant regions,'' in \textit{8th Innovations in Theoretical Computer Science Conference (ITCS 2017)}, LIPIcs \textbf{67}, 2:1 (2017).
\bibitem{Fenichel1971} N.~Fenichel, ``Persistence and smoothness of invariant manifolds for flows,'' Indiana Univ. Math. J. \textbf{21}, 193 (1971).
\bibitem{EKR2018} J.~Eldering, M.~Kvalheim, and S.~Revzen, ``Global linearization and fiber bundle structure of invariant manifolds,'' Nonlinearity \textbf{31}, 4202 (2018).
\end{thebibliography}
\end{document}